\documentclass[letterpaper]{article}
\usepackage[preprint]{aaai2027}  % Use [submission] for anonymous review.
\usepackage[hyphens]{url}  % DO NOT CHANGE THIS
\usepackage{graphicx} % DO NOT CHANGE THIS
\usepackage{natbib}  % DO NOT CHANGE THIS AND DO NOT ADD ANY OPTIONS TO IT
\usepackage{caption} % DO NOT CHANGE THIS AND DO NOT ADD ANY OPTIONS TO IT
\usepackage{algorithm}
\usepackage{algorithmic}

\usepackage{newfloat}
\usepackage{listings}
\DeclareCaptionStyle{ruled}{labelfont=normalfont,labelsep=colon,strut=off} % DO NOT CHANGE THIS
\floatstyle{ruled}
\newfloat{listing}{tb}{lst}{}
\floatname{listing}{Listing}

\usepackage{booktabs}
\usepackage{amsmath}
\usepackage{amsfonts}
\usepackage{mathtools}
\newtheorem{definition}{Definition}
\DeclareMathOperator*{\argmax}{arg\,max}

\newcommand{\mapWarehouse}{\texttt{warehouse-33-36}}
\newcommand{\mapMaze}{\texttt{maze-32-32-4}}
\newcommand{\mapEmpty}{\texttt{empty-48-48}}
\newcommand{\mapRoom}{\texttt{room-64-64-8}}
\newcommand{\mapRandom}{\texttt{random-64-64-20}}
\newcommand{\mapDen}{\texttt{den312d}}

\usepackage{cleveref}

\title{AutoGGO: LLM-Driven Auto Discovery of Guidance Graph\\for Lifelong Multi-Agent Path Finding}
\author{
    Yulun Zhang\textsuperscript{\rm 1},
    Yimin Tang\textsuperscript{\rm 2},
    Erdem Bıyık\textsuperscript{\rm 2},
    Sven Koenig\textsuperscript{\rm 3},
    Jiaoyang Li\textsuperscript{\rm 1}
}
\affiliations{
    \textsuperscript{\rm 1}Carnegie Mellon University \quad
    \textsuperscript{\rm 2}University of Southern California \quad
    \textsuperscript{\rm 3}University of California, Irvine\\
    yulunzhang@cmu.edu, yimintan@usc.edu, biyik@usc.edu, svenk@uci.edu, jiaoyangli@cmu.edu
}

\begin{document}

\maketitle
% Copyright
% Uncomment and edit the following line for camera-ready submission:
% \copyright{Copyright \copyright\ 2027, Association for the Advancement of Artificial Intelligence (www.aaai.org). All rights reserved.}

% \begin{strip}
%     \centering
%     \includegraphics[width=0.9\linewidth]{Figures/warehouse_discovery_wide.pdf}\par
%     \captionof{figure}{AutoGGO on \mapWarehouse{} with 400 agents. Each formal call evaluates a GGO method from Claude Opus 5.5 with 50 simulations per guidance graph. We plot the best mean throughput so far and the best baseline, CMA-ES~\citep{zhang2024ggo}. Arrows and move costs precede adjustments using edge usage. From call 16 to 32, AutoGGO doubles the weight on wait usage and outgoing movement edge usage. The heatmap shows the mean increase (\%) in move costs entering each vertex.}
%     \label{fig:warehouse-discovery}
% \end{strip}

\begin{abstract}

    Multi-Agent Path Finding (MAPF) seeks collision-free paths from agents' starts to their goals. Lifelong MAPF (LMAPF) continuously assigns agents new goals upon reaching their current ones. Prior work shows that optimizing a \emph{guidance graph} can mitigate congestion and improve throughput, measured in goals reached per timestep. A guidance graph is a directed weighted graph encoding moves in both directions and waits, with edge weights specifying action costs. Existing Guidance Graph Optimization (GGO) methods use evolutionary algorithms (EAs), treating the multi-robot system as a black box and optimizing edge weights through random mutation to maximize throughput. However, EA struggles in high dimensions, and optimized graphs lack explainability. We investigate large language models (LLMs) for automatically generating guidance graphs and ask three questions. (1) Can LLMs understand GGO and discover novel GGO methods that outperform the state of the art? (2) Can these methods transfer zero-shot to unseen larger graphs with similar topology? (3) Can LLMs discover explainable GGO methods that inform future GGO and LMAPF research? We present AutoGGO, a framework using LLMs to discover and test GGO methods that construct guidance graphs directly or iteratively refine them using LMAPF simulation feedback. The best LLM-discovered guidance graphs improve throughput over the state of the art on five of six maps, by up to 36.5\%. One discovered warehouse method generalizes to larger warehouses with similar layouts, improving throughput by up to 24.0\% over the state of the art. We summarize and discuss the key insights discovered by LLMs while designing these methods.

\end{abstract}

\section{Introduction}

\begin{figure}[!t]
    \centering
    \includegraphics[width=\linewidth]{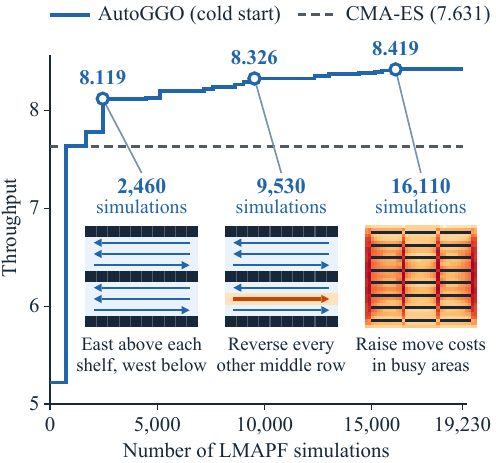}
    \caption{AutoGGO with Claude Opus 5.5 on \mapWarehouse{} (400 agents). We plot the best mean throughput so far (50 simulations per guidance graph) and the best baseline, CMA-ES~\citep{zhang2024ggo}. The orange arrow shows the preferred direction reversed between 2,460 and 9,530 simulations. The heatmap shows the mean increase (\%) in move costs entering each vertex as AutoGGO adjusts edge weights based on edge usage from 9,530 to 16,110 simulations.}
    \label{fig:warehouse-discovery}
\end{figure}

Multi-Agent Path Finding (MAPF) searches for collision-free paths that move a group of agents from their start locations to their goals~\cite{SternSoCS19}. In lifelong MAPF (LMAPF)~\cite{Li2020LifelongMP}, each agent receives a new goal upon reaching its current one, and the objective is to maximize throughput, measured as the number of goals reached per timestep.
Applications of LMAPF include automated warehouses~\cite{WurmanAAAI07,zhangLayout23}, robotics sorting systems~\cite{zhang2025tmo}, and video games~\cite{MaAIIDE17,Jansen2008DirectionMF}.

Most prior works solve LMAPF by decomposing it into a sequence of MAPF problems and solving each one~\cite{MaAAMAS17,Li2020LifelongMP,Jiang2024Competition}. This inevitably leads to myopic planning because solving each MAPF problem instance optimally does not guarantee less traffic congestion. Prior works~\cite{zhang2024ggo,Zhang2026mggo} have explored optimizing a \emph{guidance graph} to mitigate this issue. A guidance graph is a bidirected weighted graph where each directed edge corresponds to a move or wait action that agents can take and the corresponding edge weight encodes the action cost. These costs can encourage agents to follow preferred directions or take routes through less heavily used parts of the map. Guidance Graph Optimization (GGO) searches for edge weights that maximize throughput under a given LMAPF algorithm.
 \citet{zhang2024ggo} use evolutionary algorithms (EA) to directly search for edge weights while optimizing throughput. Starting from edge weights sampled from a standard Gaussian distribution, the EA iteratively mutates the existing solutions, evaluates the mutated ones with LMAPF simulations, and stops when running out of computational budget. These methods have several limitations. First, EA suffers from high-dimensional search spaces that grow with the map in GGO. Second, the optimized edge weights provide limited explanations of why their guidance is effective. Therefore, it is difficult to extract reusable design principles of guidance graphs from the optimization outcomes.

Meanwhile, recent works have explored using large language models (LLMs) to conduct automatic scientific and algorithmic discovery~\cite{Novikov2025AlphaEvolveAC,Xie2026EnhancingCS,qu2026coral}. In particular, \citet{Tang2026lateautumn} and \citet{eder2026policysearchcodespace} have tried using LLMs to automatically discover novel MAPF algorithms. Therefore, we investigate LLMs as a means of automatically discovering novel GGO methods. We ask the LLMs to write GGO methods and iteratively revise them based on feedback from LMAPF simulations. We study three research questions.
First, can LLMs understand the problem of GGO and discover methods that improve throughput over established GGO methods?
Second, can the same methods transfer to previously unseen larger maps with similar topology while keeping their code and parameters fixed?
Third, can we inspect the generated methods to identify which design choices improve throughput and explain how they affect agent movement? Beyond finding effective guidance graphs, we seek knowledge that can inform future GGO and LMAPF methods.

In this paper, we first present \emph{AutoGGO}, a framework in which LLM writes, tests, and revises GGO methods using LMAPF simulation feedback (\Cref{fig:warehouse-discovery}). A GGO method is an algorithm, implemented as executable code, that generates a guidance graph for a map. It can use the map structure, the previous guidance graph, and any relevant traffic information collected duing LMAPF simulation. Starting from existing guidance graph or graph with no guidance, we iteratively ask LLM to improve the generated GGO methods, allowing the LLM to continuously refine the GGO methods. We then compare the LLM-discovered GGO methods comparing with the SOTA~\cite{zhang2024ggo}, Finally, we analyze and summarize reusable principles and insights from the LLM-discovered GGO methods that can inform future research directions of GGO.

We make the following contributions: (1) We propose AutoGGO, a framework that uses LLMs and LMAPF simulation feedback to discover GGO methods, (2) We show that the best tested LLM-discovered GGO method for each map outperforms the SOTA on five out of six maps, with throughput gains of up to 36.5\%, (3) We demonstrate that one LLM-discovered GGO method for a small warehouse map zero-shot transfers to five previously unseen larger warehouses with similar layouts, improving throughput over the SOTA by up to 24.0\%, and (4) We analyze the discovered GGO methods and summarize reusable guidance principles and insights, including operations shared across map families and adaptations to specific map structures, to inform future GGO research.

\section{Background and Related Work}

\subsection{Lifelong Multi-Agent Path Finding}

\begin{definition}[MAPF]
    Given a graph $G=(V,E)$ with vertex set $V$ and edge set $E$ representing legal moves, the (one-shot) MAPF problem searches for collision-free paths for $k$ agents from their corresponding start to goal locations. Time is discretized into timesteps and each agent can either move to an adjacent vertex or stay at the current one. Two agents collide when they are in the same vertex or swap vertices at the same timestep. MAPF minimizes the sum-of-costs, defined as the total number of move and wait actions for all agents.
\end{definition}

\begin{definition}[Lifelong MAPF]
    Lifelong MAPF (LMAPF) is a variant of MAPF where each agent is assigned a new goal once it arrives at the current one. LMAPF maximizes the throughput, defined as the average number of goal locations arrived at by all agents at each timestep.
\end{definition}

Searching for optimal solutions for MAPF is proven to be NP-hard~\cite{YuAAAI13}. LMAPF is harder than MAPF because agents consistently get new goals. Existing works in LMAPF typically decompose the problem into a sequence of MAPF problems.

\paragraph{Search-based}
Search-based methods exhaustively search for collision-free paths for each decomposed MAPF problem. WHCA*~\cite{SilverAIIDE05} plans by using Prioritized Planning (PP)~\cite{Erdmann1987PP}. RHCR~\cite{Li2020LifelongMP} generalizes to using any one-shot MAPF algorithm, resolving collisions within a bounded planning window, and executing a prefix of the resulting paths. Other methods retain existing paths and plan for agents receiving new goals~\cite{LiuAAMAS19}. These methods typically produce solutions of high quality, but suffer from high computation time and lack scalability.

\paragraph{Rule-based}
Rule-based methods move agents step by step following predefined rules~\cite{WangICAPS08,Surynek09,boteaDiBOX2018}. Recently, PIBT\cite{okumura2019priority} becomes the backbone of SOTA rule-based algorithms. In each timestep, it ask agents for their most preferred actions in a priority order. If collisions occur, a pre-defined rule based on priority inheritance and backtracking is leveraged to resolve collisions. Recent variants have extended PIBT to plan windowed paths~\cite{YukhnevichEPIBT2025}, move heterogeneous agents~\cite{Jiang2026md-pibt}, and consider kinodynamic constraints~\cite{Zhou2025lsrbp}. While having worse solution quality compared to search-based ones, rule-based algorithms have insane scalability, being capable of coordinating up to 10k agents~\cite{Jiang2024Competition}.

\paragraph{Learning-based}
Learning-based methods typically train a shared neural policy for all agents, deciding the actions based on local observations. Prior works train the policy via imitation learning~\cite{Andreychuk_MAPFGPT_2025,JiangICRA25}, reinforcement learning~\cite{Wang2023SCRIMPSC,learntofollow2024,Jiang2026sjrl}, or a combination of both~\cite{guillaume2018primal,DamaniRAL21}. While learning-based methods have demonstrated similar solution quality to search-based ones with competitive runtime with rule-based algorithms~\cite{JiangICRA25}, they suffer from out-of-distribution scenarios and lack generalizability.

\subsection{Guidance Graph Optimization}

Guidance influences agents' preferred paths through costs or movement directions. Direction maps use past traffic to encourage consistent movement directions~\cite{Jansen2008DirectionMF}. Highways assign lower move costs to selected directed edges~\cite{Cohen2015FeasibilitySU}, and crisscross guidance alternates preferred directions across rows and columns~\cite{lironPhDthesis,li2023study}. Other methods derive move costs from planned-path usage to reduce traffic congestion~\cite{ChenAAAI24}. \citet{zhang2024ggo} unify the representation of guidance, defining the \emph{guidance graph}.

\begin{definition}[Guidance Graph]
Given a graph $G(V,E)$, a guidance graph is a bidirected weighted graph $G_g=(V,E_g,\boldsymbol{\omega})$. Its edge set is $E_g=E_{\mathrm{move}}\cup\{(v,v)\mid v\in V\}$, where $E_{\mathrm{move}}$ contains one directed edge for every legal move in $G$. Each edge has a positive weight $\omega_{(u,v)}$, which is the move cost from $u$ to $v$ when $u\neq v$ and the wait cost at $v$ when $u=v$.
\end{definition}

Planning with a guidance graph evaluates paths by the sum of their move and wait costs. Assigning different costs to opposite directions can encourage consistent movement, while increasing costs in heavily used areas can redirect traffic. The problem of searching for the optimal guidance graph if known as Guidance Graph Optimization (GGO).

\begin{definition}[Guidance Graph Optimization]
Given a graph $G(V,E)$, a LMAPF algorithm, and positive edge-weight bounds $0<\omega_{\mathrm{lb}}\leq\omega_{\mathrm{ub}}$, GGO searches for weights that maximize an objective $f$. In this work, $f(\boldsymbol{\omega})$ is the mean throughput obtained by simulating the algorithm with the guidance graph under a fixed evaluation setup. The optimization problem is
\begin{equation}
\boldsymbol{\omega}^{\star}=\argmax_{\omega_{\mathrm{lb}}\leq\boldsymbol{\omega}\leq\omega_{\mathrm{ub}}} f(\boldsymbol{\omega}).
\label{eq:ggo}
\end{equation}
\end{definition}

\citet{zhang2024ggo} propose two GGO methods. The first applies Covariance Matrix Adaptation Evolutionary Strategy (CMA-ES)~\cite{hansen2016cmaes} directly to the edge weights of a particular map. The second, Parameterized Iterative Update (PIU), uses CMA-ES to optimize a neural update model. Starting from an unweighted guidance graph, PIU alternates simulation with model updates based on the previous edge weights and measured edge usage. The learned update model can also generate guidance graphs for larger maps with similar layouts. A recent variant considers jointly optimizing edge weights and directions~\cite{Zhang2026mggo}. Online GGO generalizes from a static graph to a dynamic policy that updates the guidance graph periodically based on real-time traffic information.

\subsection{LLM-Assisted Algorithm Discovery}

LLMs can participate in algorithm discovery by proposing executable code and revising it using evaluation feedback. AlphaEvolve combines LLM-generated code changes with evolutionary search and automated evaluators to improve algorithms for scientific and computational tasks~\cite{Novikov2025AlphaEvolveAC}. In combinatorial optimization, \citet{Xie2026EnhancingCS} use LLMs and evolutionary search to design heuristics that remove parts of a vehicle-routing solution before reconstruction. CORAL~\cite{qu2026coral} supports sustained discovery through parallel LLM execution and shared persistent memory, allowing findings from different attempts to inform subsequent exploration.

Automatic algorithmic discovery has been recently applied to MAPF. \citet{eder2026policysearchcodespace} search over planning and task-dispatch code using simulation feedback and correctness verification. \citet{Tang2026lateautumn} specialize an existing general LMAPF algorithm for specific warehouse settings, identifying improvements to task assignment and path planning. However, no prior works have leveraged LLM to automatically discover guidance graphs.

\section{AutoGGO}

\begin{figure*}[t]
    \centering
    \includegraphics[width=\textwidth]{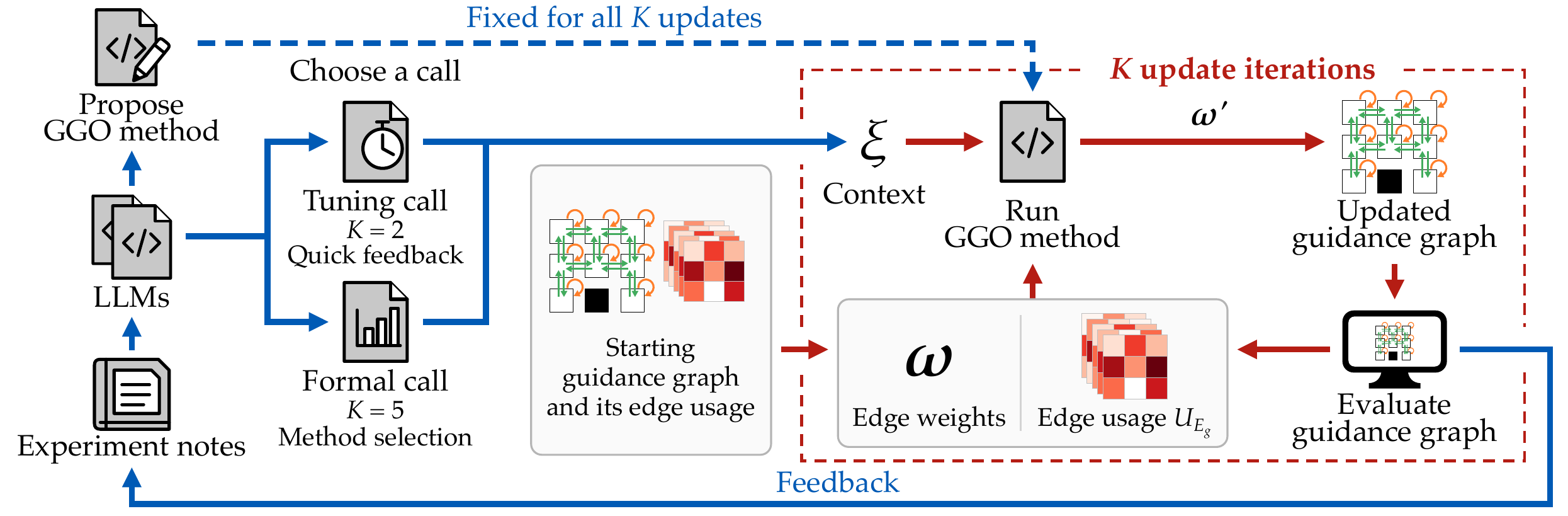}
    \caption{AutoGGO pipeline. The LLMs consult the shared experiment notes to propose a GGO method and choose a tuning or formal call. Functional Iterative Update (red dashed box) takes the starting guidance graph and its edge usage as inputs. Each of the $K$ iterations applies the same GGO method and evaluates the updated guidance graph. The LLMs record feedback from either call in the experiment notes.}
    \label{fig:autoggo-pipeline}
\end{figure*}

AutoGGO discovers GGO methods by combining LLM code generation with LMAPF simulation feedback. \Cref{fig:autoggo-pipeline} shows the procedure. The LLMs write a candidate GGO method, whose code generates and refines guidance graphs. We evaluate each guidance graph to obtain its mean throughput and edge usage. The result of the evaluation guides subsequent code revisions. At the search limit, we retain the GGO method with the highest mean throughput.

\subsection{Functional Iterative Update}
\label{sec:functional-iterative-update}

Suppose we optimize guidance for a graph $G=(V,E)$. 
% At each update iteration, the previous guidance graph is $G_g=(V,E_g,\boldsymbol{\omega})$. 
Inspired by the PIU procedure of \citet{zhang2024ggo}, we introduce Functional Iterative Update (FIU), where an LLM-generated GGO method $\pi$ iteratively updates the guidance graph over $K$ iterations. For the first update, $\pi$ uses the starting guidance graph and its edge usage (\Cref{fig:autoggo-pipeline}). Cold starts use an unweighted guidance graph, where all edge weights are 1, while warm starts use the best optimized guidance graph from \citet{zhang2024ggo}.
To help the LLM understand GGO, we also include examples of edge-weight changes and their simulation results on a warehouse map, helping the LLM understand how edge-weight changes can affect traffic and throughput.
% They describe using the geometric mean of movement edge usage in opposite directions to adjust move costs, increasing move costs using wait usage and incoming movement edge usage at destination vertices, and moving edge weights 6.25\% toward newly computed values at each update iteration.

In each iteration of FIU, $\pi$ receives (1) the edge usage $U_{E_g}\in\mathbb{R}_{\geq0}^{|E_g|}$ of the previous guidance graph $G_g$, averaged across $N_e$ simulations, where each entry is the average number of times each edge is used in $G_g$, (2) the previous guidance graph $G_g(V, E_g, \boldsymbol{\omega})$, and (3) the update context $\xi$, including the graph $G$, a positive integer agent count $N_a$, an update iteration index in $\{0,\ldots,K-1\}$, the total number $K$ of update iterations, and positive real edge-weight bounds $[\omega_{\mathrm{lb}},\omega_{\mathrm{ub}}]$. Given these inputs, $\pi$ computes the updated guidance graph's edge-weight vector $\boldsymbol{\omega}'\in[\omega_{\mathrm{lb}},\omega_{\mathrm{ub}}]^{|E_g|}$ as $\boldsymbol{\omega}'=\pi(\boldsymbol{\omega},U_{E_g},\xi)$, forming the updated guidance graph $G_g'(V, E_g, \boldsymbol{\omega}')$. We run $N_e$ LMAPF simulations with $G_g'$ to obtain its mean throughput and edge usage. The next update uses $G_g'$ and its edge usage. After $K$ iterations, we compare GGO methods using the last guidance graph's mean throughput.
% A GGO method can construct a guidance graph in the first update iteration and return the same edge weights in later update iterations, or refine the edge weights using the edge usage of the previous guidance graph.

\subsection{LLM-Assisted Auto Function Discovery}

We ask the LLM to discover novel GGO methods to maximize mean throughput.
We use CORAL~\cite{qu2026coral} to run four instances of the same LLM concurrently. The blue arrows in \Cref{fig:autoggo-pipeline} show how each instance uses the shared experiment notes to write or revise a GGO method and choose between a \emph{tuning call} and a \emph{formal call}. The LLM instances share a code repository so that they can combine changes tested separately. For example, in formal call 14 on \mapWarehouse{}, one instance reduced move costs against the preferred direction beside shelves and within aisles. In call 15, another instance alternated the preferred direction between east and west on the middle rows of successive aisles. The first instance combined both changes in call 16 (\Cref{fig:warehouse-discovery}).

All calls in a discovery run use the same starting guidance graph. The LLMs can revise the GGO method $\pi$ between calls, while FIU holds $\pi$ fixed within each call. Since LMAPF simulations are computationally expensive, we ask the LLMs to test changes with \emph{tuning calls} and reserve \emph{formal calls} for promising GGO methods. Tuning calls provide faster feedback by using fewer update iterations $K$ and fewer simulations $N_e$ per guidance graph. The larger $N_e$ in formal calls yields a more precise estimate of mean throughput. We keep the simulation time $T$ fixed for both types of calls. The LLMs decide which type of call to use based on the experiment note.

After each successful call, CORAL reports the mean and standard error of the throughput of each updated guidance graph during FIU. The LLMs record which changes increased or decreased mean throughput in the experiment notes. The four instances share a budget of $N_{eval}$ formal calls and can make any number of tuning calls. We retain the GGO method whose last guidance graph achieves the highest mean throughput among formal calls.

\section{Experiments}
\label{sec:experiments}

We evaluate whether AutoGGO discovers GGO methods that improve throughput over existing GGO methods and whether the discovered methods transfer to larger maps. 
% We first compare guidance graphs optimized for six benchmark maps, then transfer a warehouse GGO method to five larger warehouses without changing its code or parameters.

\subsection{Experiment Setup}

% Graph sizes follow Table 2 of writing_samples/2024_ggo.pdf; agent counts
% and warm-start sources are verified in coral_task/setups-warm/*/task.yaml.
\begin{table}[t]
    \centering
    \setlength{\tabcolsep}{3pt}
    \begin{tabular}{lrrrl}
        \toprule
        Map & $|V|$ & $|E_g|$ & $N_a$ & Warm start \\
        \midrule
        \mapWarehouse{} & 948 & 4,074 & 400 & CMA-ES \\
        \mapMaze{} & 790 & 3,484 & 400 & PIU \\
        \mapEmpty{} & 2,304 & 11,328 & 1,000 & PIU \\
        \mapRoom{} & 3,232 & 14,340 & 1,500 & PIU \\
        \mapRandom{} & 3,270 & 13,568 & 1,500 & CMA-ES \\
        \mapDen{} & 2,445 & 11,227 & 1,200 & CMA-ES \\
        \bottomrule
    \end{tabular}
    \caption{Experiment settings. $N_a$ is the number of agents. Each guidance graph has $|V|$ wait edges and $|E_g|-|V|$ movement edges. The last column identifies the method that produced the warm-start guidance graph.}
    \label{tab:experiment-maps}
\end{table}

\begin{table*}[t]
    \centering
    \setlength{\tabcolsep}{1.8pt}
    \begingroup
    \small
    \begin{tabular}{lrrrrrr}
        \toprule
        GGO method & \mapWarehouse{} & \mapMaze{} & \mapEmpty{} & \mapRoom{} & \mapRandom{} & \mapDen{} \\
        \midrule
        CMA-ES & $7.651\pm0.023$ & $1.398\pm0.053$ & $24.041\pm0.026$ & $3.127\pm0.018$ & $8.998\pm0.136$ & $4.980\pm0.027$ \\
        PIU & $7.260\pm0.028$ & $1.466\pm0.039$ & $25.983\pm0.026$ & $3.166\pm0.027$ & $8.431\pm0.212$ & $4.868\pm0.030$ \\
        \midrule
        Cold start: Luna & $8.066\pm0.029$ & $1.150\pm0.045$ & $24.144\pm0.030$ & $2.972\pm0.022$ & $7.303\pm0.196$ & $3.296\pm0.033$ \\
        Cold start: Sol & $8.204\pm0.021$ & $1.253\pm0.037$ & $26.747\pm0.023$ & $3.201\pm0.025$ & $8.301\pm0.142$ & $4.740\pm0.027$ \\
        Cold start: Opus & $\mathbf{8.422\pm0.024}$ & $1.285\pm0.029$ & $\mathbf{27.018\pm0.024}$ & $3.073\pm0.031$ & $\mathbf{12.280\pm0.270}$ & $\mathbf{5.088\pm0.027}$ \\
        \midrule
        Warm start: Luna & $7.917\pm0.023$ & $1.464\pm0.041$ & $26.049\pm0.025$ & $3.182\pm0.030$ & $9.319\pm0.150$ & $4.997\pm0.026$ \\
        Warm start: Sol & $7.871\pm0.029$ & $1.473\pm0.043$ & $26.095\pm0.024$ & $3.299\pm0.028$ & $9.150\pm0.139$ & $4.970\pm0.028$ \\
        Warm start: Opus & $8.205\pm0.029$ & $\mathbf{1.488\pm0.042}$ & $26.386\pm0.024$ & $\mathbf{3.460\pm0.023}$ & $9.882\pm0.258$ & $5.065\pm0.024$ \\
        \midrule
        Gain & $+10.1\%$ & $+1.5\%$ & $+4.0\%$ & $+9.3\%$ & $+36.5\%$ & $+2.2\%$ \\
        \bottomrule
    \end{tabular}
    \endgroup
    \caption{Mean throughput $\pm$ 95\% confidence interval across $N_e=50$ simulations of 1,000 timesteps. Luna: GPT-6-Luna; Sol: GPT-6.1-Sol; Opus: Claude Opus 5.5. Bold marks the highest mean throughput per map. Gain compares it with the stronger baseline.}
    \label{tab:benchmark-throughput}
\end{table*}

\paragraph{Maps and LMAPF algorithm}
\Cref{tab:experiment-maps} summarizes the six maps. We select a warehouse map commonly used in prior LMAPF research~\cite{Li2020LifelongMP} and five maps from the MAPF benchmark~\cite{SternSoCS19} to cover distinct map topologies. $N_a$ specifies the numbers of agents we use in each map. \emph{Warm start} specifies the guidance graph that we use as the warm start in FIU. We select the best method based on experimental results from \citet{zhang2024ggo}. For LMAPF algorithm, we use PIBT~\cite{okumura2019priority}. PIBT has a planning time limit of 1 second per timestep.

\paragraph{AutoGGO settings}
We queried GPT-6-Luna~\cite{openai2026gpt6} (\texttt{openai.gpt-6-luna}) on October 26, 27, and 29, GPT-6.1-Sol~\cite{openai2026gpt61sol} (\texttt{openai.gpt-6.1-sol}) on October 27--29, and Claude Opus 5.5~\cite{anthropic2026opus55} (\texttt{global.anthropic.claude-opus-5-5[1m]}) on October 29, 2026 (UTC). We set reasoning effort to high in CORAL and left other decoding parameters, including temperature and top-$p$, unspecified. The prompts describe the map, method interface, and baseline throughputs.

% Call settings: coral_task/setups/*/task.yaml and remote/piu_eval.py.
We conduct one cold-start and one warm-start discovery run per map and LLM, for 36 runs in total. Four LLM instances share $N_{eval}=40$ formal calls per run and can make unlimited tuning calls. We set $(N_e,K)$ to $(10,2)$ for tuning calls and $(50,5)$ for formal calls. We use $T=1{,}000$ timesteps and edge-weight bounds $[\omega_{\mathrm{lb}},\omega_{\mathrm{ub}}]=[0.1,100]$. Additional setups are avaialble in Appendix~\ref{appen:add-exp-setup}.

\paragraph{Baselines and throughput measurement}
We compare with the released guidance graphs of direct CMA-ES and PIU~\cite{zhang2024ggo}, the current state-of-the-art GGO methods. For all baseline GGO methods, we optimize the guidance graphs with a maximum of 50,000 LMAPF simulations, and select the guidance graph with the highest throughput for comparison.
 Within each AutoGGO run, we select the GGO method whose last guidance graph achieves the highest mean throughput among formal calls. Since we only upperbound the number of formal calls and not the tuning calls, it is possible that AutoGGO runs takes more than 50,000 LMAPF simulations. If it happens, we consider the best GGO method before such budget limit.

\paragraph{Computation Resource and Implementation Details}
We conduct experiments on a local machine with Ubuntu 20.04, 64-core AMD Threadripper 3990X, NVIDIA RTX 3090, and 192\,GB RAM. We use public open-source implementation of CORAL 0.7.22.dev7\footnote{\url{https://github.com/Human-Agent-Society/CORAL}} with Codex 0.164.0.759 or 0.165.0.788 and Claude Code 2.1.312, PIBT\footnote{\url{https://github.com/lunjohnzhang/WPPL}}, and baseline GGO methods\footnote{\url{https://github.com/lunjohnzhang/ggo_public}}.
% We set no memory limit per simulation.
% We allow 20\,s per GGO method invocation (1,200\,s for transfer). In CORAL, \texttt{agents.timeout} is 1,200\,s. Tuning and formal calls have a 420\,s limit (240\,s for the initial GPT-6-Luna cold start on \mapWarehouse{}).

\subsection{Results}

% Means and SEs: report/data.json, grid[map].methods[method].A and
% grid[map].ours[configuration].A. Winners in each run have the highest mean throughput of the last guidance graph among formal calls.

\begin{table}[t]
    \centering
    \begingroup
    \small
    \setlength{\tabcolsep}{1.5pt}
    \begin{tabular*}{\columnwidth}{@{\extracolsep{\fill}}lrrrrrr@{}}
        \toprule
        & \multicolumn{3}{c}{LMAPF simulations} & \multicolumn{3}{c}{Time (hours)} \\
        \cmidrule(lr){2-4}\cmidrule(lr){5-7}
        Map & Formal & Tuning & Total & Eval & LLM & Run \\
        \midrule
        \mapWarehouse{} & 12,000 & 7,230 & 19,230 & 0.41 & 0.50 & 1.09 \\
        \mapMaze{}      & 11,700 & 3,450 & 15,150 & 0.21 & 0.41 & 0.69 \\
        \mapEmpty{}     & 11,700 & 9,300 & 21,000 & 1.12 & 0.85 & 2.14 \\
        \mapRoom{}      & 9,900 & 4,560 & 14,460 & 1.89 & 0.62 & 2.63 \\
        \mapRandom{}    & 11,100 & 7,120 & 18,220 & 2.49 & 0.88 & 3.65 \\
        \mapDen{}       & 11,700 & 16,160 & 27,860 & 2.07 & 1.68 & 4.12 \\
        \midrule
        AutoGGO mean & 11,350 & 7,970 & 19,320 & 1.37 & 0.82 & 2.39 \\
        \midrule
        CMA-ES & -- & -- & 50,000 & -- & -- & -- \\
        PIU & -- & -- & 50,000 & -- & -- & -- \\
        \bottomrule
    \end{tabular*}
    \endgroup
    \caption{Computational cost of the best AutoGGO run on each map in \Cref{tab:benchmark-throughput} (Claude Opus 5.5). \emph{Eval} totals the time spent on FIU runs. \emph{LLM} estimates the time spent in LLM reasoning, including waiting for LLM API calls. We average both times over four LLM instances. \emph{Run} is the total time of the AutoGGO runs, including FIU, LLM reasoning, and other overheads.}
    \label{tab:simulation-counts}
\end{table}

\paragraph{AutoGGO vs.\ state-of-the-art GGO}
To evaluate the optimized guidance graphs, we run 50 simulations with $T=1{,}000$. We then compute percentage gains compared to the best baseline GGO methods.
\Cref{tab:benchmark-throughput} reports the numerical results, comparing the guidance graphs generated by the LLM-discovered GGO methods with the two GGO baselines. We report results in the format of $x \pm y$, where $x$ is the average and $y$ is the 95\% confidence interval, computed using Student's $t$ distribution with 49 degrees of freedom.
The best AutoGGO configuration outperforms the strongest baseline on five of the six maps. The largest gain is on \mapRandom{}, where cold-start Claude Opus 5.5 increases throughput from 8.998 to 12.280, a 36.5\% improvement over direct CMA-ES. The corresponding gains are 10.1\% on \mapWarehouse{}, 9.3\% on \mapRoom{}, 4.0\% on \mapEmpty{}, and 2.2\% on \mapDen{}. On \mapMaze{}, warm-start Claude Opus 5.5 achieves $1.488\pm0.042$ compared with PIU's $1.466\pm0.039$; its numerical gain of 1.5\% is within the measurement uncertainty.

Interestingly, cold starts finds better GGO methods than warm starts in 4 out of 6 maps. Cold-start Claude Opus 5.5 produces the highest throughput on \mapWarehouse{}, \mapEmpty{}, \mapRandom{}, and \mapDen{}, showing that the LLM can generate effective guidance graphs without starting from optimized edge weights. Warm starts produce the highest throughput on \mapRoom{} and \mapMaze{}, and every warm-start configuration remains close to or above its starting baseline. We conjecture that warm starting the FIU with an optimized guidance graph bias the LLM towards trying guidance graphs that are numerically close to the optimized guidance, instead of exploring more diverse guidance that are potentially radically different from and better than the warm starting guidance graph.

\begin{figure*}[!t]
    \centering
    \includegraphics[width=\textwidth]{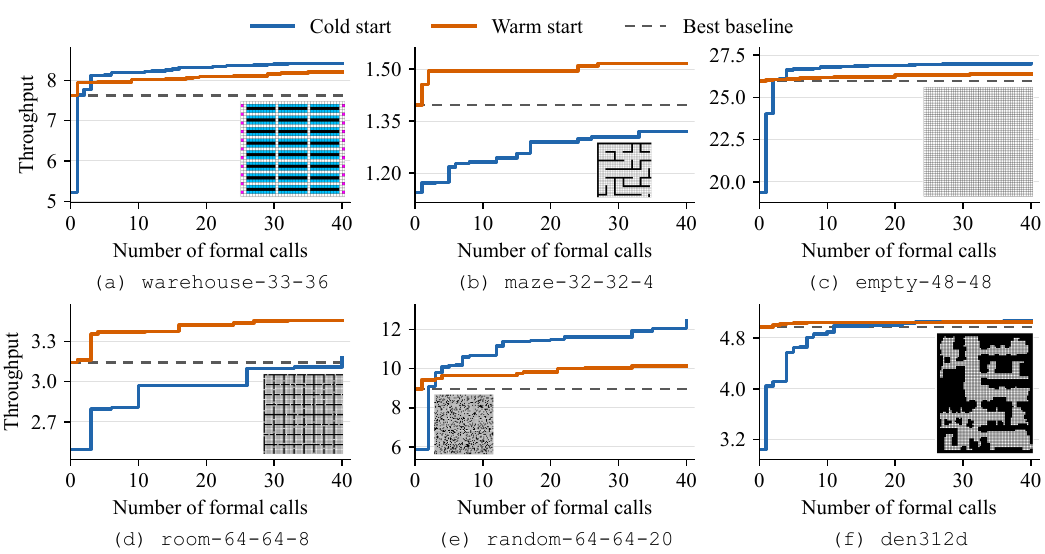}
    \caption{Cold-start and warm-start discovery progress on the six maps. All shown runs use Claude Opus 5.5 except cold-start \mapRoom{}, which uses GPT-6.1-Sol. The $x$-axis counts formal calls. Each value shows the highest mean throughput observed so far among formal calls for a GGO method's last guidance graph in FIU. Dashed lines show the strongest baseline.}
    \label{fig:discovery-progress}
\end{figure*}

% Table 3 uses the highest mean throughput in report/data.json for each map.
% Simulations: sum N_e * len(per_iter) over formal and tuning calls, including partial calls.
% CORAL archives in runs/INDEX.json. Clip intervals to first prompt through auto_stop.json.
% Eval: merge submission-to-result intervals per instance (attempt file mtime + 0.5 s).
% Include invalid and crashed calls. Count pending calls up to auto_stop.json.
% LLM: from prompt or tool result through assistant output, excluding Eval and
% matched tool_use to tool_result intervals. This already includes reasoning.
% Average per-instance totals over four instances, then across maps before rounding.
\paragraph{Computational Time}
\Cref{fig:discovery-progress} plots the highest mean throughput observed so far against the number of formal calls. To measure the computational cost of AutoGGO, we count the LMAPF simulations completed in both formal and tuning calls. The six AutoGGO runs in \Cref{tab:simulation-counts} use 14,460--27,860 simulations each, or 28.9\%--55.7\% of the 50,000 simulations that CMA-ES and PIU each use per optimization run~\cite{zhang2024ggo}.

In \Cref{tab:simulation-counts}, we also measure the total wall-clock time of the AutoGGO runs. Across all 36 discovery runs, AutoGGO takes 1.32 hours per run on average. The six runs in \Cref{tab:simulation-counts} take 0.69--4.12 hours each.
FIU and LLM reasoning constitute most of the time in AutoGGO. Across these six runs, each LLM instance spends 1.37 hours on FIU and 0.82 hours on LLM API calls on average. This LLM time includes reasoning and response generation.

% Transfer: report/data.json, grid[warehouse-*].ours.cold_opus.A and
% methods["PIU Transfer"].A; protocol documented in report/index_en.html.
\begin{table*}[t]
    \centering
    \begin{tabular}{lrrrrrr}
        \toprule
        Map size & $|V|$ & $|E_g|$ & $N_a$ & PIU Transfer & AutoGGO & Gain \\
        \midrule
        $45\times47$ & 1,675 & 7,223 & 700 & $8.306\pm0.013$ & $\mathbf{8.522\pm0.016}$ & $+2.6\%$ \\
        $57\times58$ & 2,606 & 11,260 & 1,200 & $9.250\pm0.016$ & $\mathbf{11.033\pm0.023}$ & $+19.3\%$ \\
        $69\times69$ & 3,741 & 16,185 & 1,750 & $9.997\pm0.015$ & $\mathbf{12.397\pm0.018}$ & $+24.0\%$ \\
        $81\times80$ & 5,080 & 21,998 & 2,300 & $10.615\pm0.018$ & $\mathbf{13.156\pm0.021}$ & $+23.9\%$ \\
        $93\times91$ & 6,623 & 28,699 & 2,950 & $11.398\pm0.016$ & $\mathbf{14.135\pm0.022}$ & $+24.0\%$ \\
        \bottomrule
    \end{tabular}
    \caption{Warehouse transfer with one fixed GGO method discovered on \mapWarehouse{} by cold-start Claude Opus 5.5. We report mean throughput $\pm$ one standard error over 50 simulations. PIU Transfer is the strongest prior baseline tested on each target. Gain is relative to PIU Transfer.}
    \label{tab:warehouse-transfer}
\end{table*}

\paragraph{Transferability of AutoGGO}
We next transfer the cold-start Claude Opus 5.5 method discovered on \mapWarehouse{}, which has the highest throughput among all AutoGGO variants, to five larger warehouses of similar topologies from \citet{zhang2024ggo}. The large warehouse maps repeat the \mapWarehouse{}'s local shelf and aisle layout, growing from 948 traversable vertices on the source map to 6,623 on the $93\times91$ warehouse. \Cref{tab:warehouse-transfer} lists the target graph sizes and agent counts. We keep the GGO method's code and parameters fixed, start from an unweighted guidance graph on each target, and apply FIU with $K=5$, $N_e=50$, and $T=1{,}000$.

The transferred AutoGGO method outperforms PIU Transfer~\cite{zhang2024ggo} on all five larger warehouses. Its gain rises from 2.6\% on the $45\times47$ warehouse to approximately 24\% on the three largest targets, reaching throughput 14.135 with 2,950 agents on the $93\times91$ warehouse. This result supports transfer across map sizes when the local layout is preserved.

\section{Discussion: Discovery of AutoGGO}
\label{sec:discussion}

We analyze the discovered GGO methods to extract general guidelines shared by maps with different layouts and map-specific guidelines for particular map structures. Unless stated otherwise, gains in mean throughput are relative to the highest mean throughput from an earlier formal call in the same discovery run; initial cold-start gains are relative to the mean throughput of the unweighted starting guidance graph.

\subsection{General Guidelines}
\label{sec:general-guidelines}

\paragraph{Adapt crisscross guidance to the map.}
Crisscross guidance~\cite{lironPhDthesis} assigns lower move costs to alternating directions on neighboring rows and columns. While it is extensively studied in prior works~\cite{Cohen2015FeasibilitySU,li2023study}, it is not shown to outperform the baseline GGO methods in \citet{zhang2024ggo}. Surprisingly, crisscross provides an effective starting point across different maps, and AutoGGO adapts its preferred directions, move costs, and wait costs to each map. The first discovered methods improve throughput from 5.875 to 9.077 on \mapRandom{} (+54.5\%), from 19.388 to 24.033 on \mapEmpty{} (+24.0\%), and from 3.048 to 4.041 on \mapDen{} (+32.6\%). All three methods prefer east on even rows and west on odd rows, with row and column indices starting at zero. Even columns prefer south on \mapRandom{} and \mapDen{}, and north on \mapEmpty{}; odd columns reverse these preferences. On \mapRandom{}, the method uses move costs of approximately 0.58 and 1.73 in the preferred and opposite directions and a wait cost of 3. On \mapEmpty{}, the corresponding move costs are 1 and 2, and the wait cost is 1. Relative to the published Crisscross baseline on the same discovery simulations, these initial methods achieve gains of 24.5\% and 0.7\%, respectively; the initial \mapDen{} method remains 2.5\% below Crisscross.

We conjecture that prior works do not fully exploit the potential of crisscross because it takes significant manual labor to tune the preferred direction and edge weights of crisscross for specific maps. Therefore, future GGO research maybe consider crisscross as a basis of optimization for different kinds of maps, instead of start optimizing from scratch.

\paragraph{Deal with high wait usage.}
Wait usage counts how often agents wait at each vertex during simulation. Throughout the GGO works~\cite{zhang2024ggo,Zhang2026mggo}, high wait usage is a clear indicator of traffic congestion. AutoGGO increases move costs entering vertices with high wait usage to encourage agents to use other paths when available. On \mapEmpty{}, the GGO method adds 0--0.25 to move costs entering each vertex according to wait usage of the unweighted starting guidance graph, then keeps the resulting guidance graph fixed. Mean throughput improves from 26.125 to 26.603 (+1.8\%).
On \mapRandom{}, a GGO method increases move costs entering vertices with high wait usage while adjusting relative move costs in opposite directions. Together with changes to preferred directions and wait costs, this improves mean throughput from 10.181 to 10.595 (+4.1\%). The adjustment based on wait usage can increase a move cost even when the adjustment based on movement edge usage in opposite directions favors that move.

\paragraph{Deal with high move edge usage.}
Prior works use measured or predicted movement edge usage to guide agents' moves~\cite{ChenAAAI24,zhang2024ggo,ZangAAAI25,Zhang2026mggo}. High movement edge usage is more deceptive than wait usage because high movement edge usage can occur on frequently used paths and alongside congestion, requiring different adjustments on the edge weights.

On \mapRoom{}, AutoGGO determines that high edge usage corresponds to popularity and decides to promote agents to use edges with high usage more frequently.
The discovered GGO method compares movement edge usage in opposite directions on edges touching doors and increases the move cost in the less-used direction. With movement edge usage of 80 versus 20, it multiplies this move cost by approximately 3.32 before applying the edge-weight bounds. It retains the starting PIU wait costs~\cite{zhang2024ggo}, which the previous best GGO method changed. Mean throughput improves from 3.163 to 3.355 (+6.1\%).

On \mapRandom{}, interestingly, AutoGGO applies a mixed strategy. Similar to \mapRoom{}, a discovered GGO method adjusts relative move costs in opposite directions. On the other hand, it sums movement edge usage from the previous guidance graph over all edges entering and leaving each vertex. From the second FIU update iteration, it increases every move cost entering a given vertex by the same percentage, with larger sums producing larger increases of up to approximately 35\%. This makes paths through heavily used vertices more expensive and encourages agents to use alternative paths. There collectively improves mean throughput from 10.676 to 11.165 (+4.6\%).

% We conjecture that movement edge usage can inform both where to increase move costs and which directions to prefer. Therefore, future GGO research may jointly optimize these adjustments, using map structure and throughput feedback to choose where each applies.

\subsection{Map-Specific Guidelines}
\label{sec:map-specific-guidelines}

\begin{figure}[t]
    \centering
    \includegraphics[width=\columnwidth]{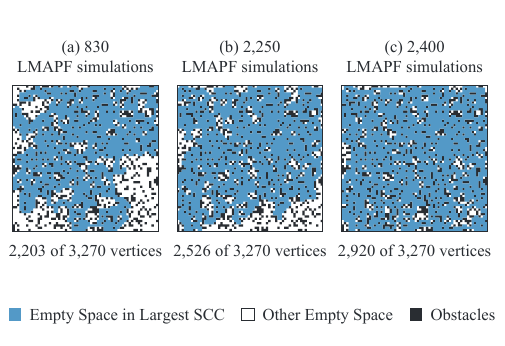}
    \caption{Number of vertices of in the largest SCC of \mapRandom{} throughout the AutoGGO run with Claude Opus 5.5 and cold start.}
    \label{fig:random-connectivity}
\end{figure}

Aside from general guidelines, AutoGGO finds distinctive GGO methods in different maps due to their varied topology.

\paragraph{\mapRandom{}.}
AutoGGO uses an interesting intermediate representation to adjust the guidance graph.
When choosing preferred directions of the edges, it checks how much of the map can be reached using movement edges in preferred directions. Specifically, it constructs a directed graph $G'=(V,E')$, where $E'=\{(u,v)\in E_{\mathrm{move}}\mid\omega_{(u,v)}<\omega_{(v,u)}\}$ contains exactly the movement edges in preferred directions. It then tries to maximize the number of vertices in the largest strongly connected component (SCC) in $G'$.
To do it, it reverses preferred directions on whole rows and columns enlarges size of the SCC from 2,526 to 2,920 of 3,270 vertices (\Cref{fig:random-connectivity}). Within an SCC, every vertex can reach every other without moving against preferred directions. Combined with the adjustment based on wait usage, this GGO method achieves the 4.1\% gain above. The size of the largest SCC therefore provides a structural criterion for testing changes to preferred directions alongside mean throughput. Future works can explore more structured and novel ways to leverage this representation to develop better GGO methods.

\begin{figure}[t]
    \centering
    \includegraphics[width=\columnwidth]{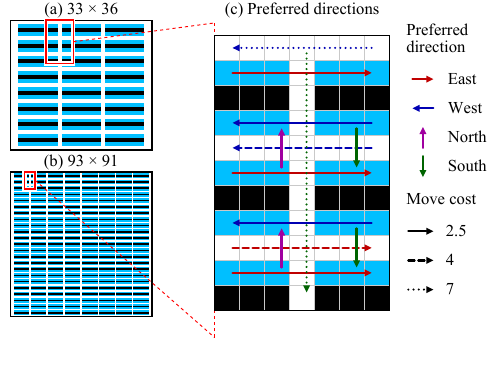}
    \caption{Shared local guidance in \mapWarehouse{} and the $93\times91$ warehouse. Black cells are shelves and blue cells are endpoints; arrow colors show preferred directions. Arrow line style indicates the move cost against the preferred direction when the move cost in the preferred direction is 1.}
    \label{fig:warehouse-guidance}
\end{figure}

\paragraph{Warehouse maps.}
Warehouse maps are typically consisted of repeated regular local structures. AutoGGO leverages these local structures to generate GGO methods that can generalizes across warehouse maps of different sizes with similar topology.
Specifically, it assign preferred directions according to the role of each row or column. \Cref{fig:warehouse-guidance} visualizes the optimized guidance graph. The GGO method prefers east above shelves and west below them and alternates the preferred direction of the middle rows. Introducing these preferred directions with tuned edge weights and retaining the guidance graph improves 7.777 to 8.326 (+7.05\%).

It is interesting that tuning guidance graph locally in one area of the warehouse map and repeatedly apply it in the rest of the map can greatly outperform optimizing all edge weights joinly, as the baselines do~\cite{zhang2024ggo}. Therefore, future works can explore the possibility of segmenting a large map into small similar graphs and optimize a guidance graph for each segmented graph. This simple divide-and-conquer strategy might outperform jointly optimizing all edge weights because a well-segmented map can group highly relevant edges together and greatly simply the problem of GGO.

\section{Conclusion}

This paper proposes AutoGGO, a LLM-driven framework that automatically discovers novel GGO methods. Results that our discovered GGO methods greatly outperforms the baselines in both the maps they are optimized for and in largers maps with similar topology.
On five of the six benchmark maps, the best GGO methods discovered by AutoGGO improve mean throughput over the stronger of CMA-ES and PIU, with the largest gain of 36.5\% on \mapRandom{}. On \mapWarehouse{}, AutoGGO assigns preferred directions and move costs according to the local arrangement of shelves and aisles. Applied unchanged to five larger warehouses, this GGO method improves mean throughput over PIU Transfer by 2.6\%--24.0\%.

Our findings suggest three directions for future work. First, we can compute the size of the largest SCC following the preferred direction between each pair of adjacent vertices to guide the optimization of guidance graph. Second, we can study how wait usage and movement edge usage together indicate when to favor the more frequently used direction and when to redirect agents to other paths. Finally, we may exploit the structure of the maps, dividing a large map into smaller ones and optimizing a guidance graph for each to simplify the problem of GGO.

\bibliography{aaai2027}

@ARTICLE{DamaniRAL21,  
    author={Damani, Mehul and Luo, Zhiyao and Wenzel, Emerson and Sartoretti, Guillaume},  
    journal={IEEE Robotics and Automation Letters},   
    title={{PRIMAL$_2$}: Pathfinding Via Reinforcement and Imitation Multi-Agent Learning - Lifelong},   
    year={2021},  
    volume={6},  
    number={2},  
    pages={2666--2673},  
}

@INPROCEEDINGS{Erdmann1987PP,
  author={Erdmann, M. and Lozano-Perez, T.},
  booktitle={Proceedings. 1986 IEEE International Conference on Robotics and Automation}, 
  title={On multiple moving objects}, 
  year={1986},
  volume={3},
  number={},
  pages={1419--1424},
  doi={10.1109/ROBOT.1986.1087401}}

@inproceedings{MaAAMAS17,
  author    = {Hang Ma and
               Jiaoyang Li and
               T. K. Satish Kumar and
               Sven Koenig},
  title     = {Lifelong Multi-Agent Path Finding for Online Pickup and Delivery Tasks},
  booktitle = {Proceedings of the International Conference on Autonomous Agents and Multiagent Systems (AAMAS)},
  pages     = {837--845},
  year      = {2017}
}

@inproceedings{LiuAAMAS19,
  author    = {Minghua Liu and
               Hang Ma and
               Jiaoyang Li and
               Sven Koenig},
  title     = {Task and Path Planning for Multi-Agent Pickup and Delivery},
  booktitle = {Proceedings of the International Conference on Autonomous Agents and Multi-Agent Systems (AAMAS)},
  pages     = {1152--1160},
  year      = {2019}
}

@inproceedings{SternSoCS19,
  author    = {Roni Stern and
               Nathan R. Sturtevant and
               Ariel Felner and
               Sven Koenig and
               Hang Ma and
               Thayne T. Walker and
               Jiaoyang Li and
               Dor Atzmon and
               Liron Cohen and
               T. K. Satish Kumar and
               Roman Bart{\'{a}}k and
               Eli Boyarski},
  title     = {Multi-Agent Pathfinding: Definitions, Variants, and Benchmarks},
  booktitle = {Proceedings of the International Symposium on Combinatorial Search (SoCS)},
  pages     = {151--159},
  year      = {2019}
}

@inproceedings{YuAAAI13,
  author    = {Jingjin Yu and
               Steven M. LaValle},
  title     = {Structure and Intractability of Optimal Multi-Robot Path Planning on Graphs},
  booktitle = {Proceedings of the {AAAI} Conference on Artificial
               Intelligence (AAAI)},
  pages     = {1444--1449},
  year      = {2013}
}

@inproceedings{WurmanAAAI07,
  author    = {Peter R. Wurman and
               Raffaello D'Andrea and
               Mick Mountz},
  title     = {Coordinating Hundreds of Cooperative, Autonomous Vehicles in Warehouses},
  booktitle = {Proceedings of the {AAAI} Conference on Artificial Intelligence (AAAI)},
  pages     = {1752--1760},
  year      = {2007}
}

@inproceedings{Surynek09,
  author    = {P. Surynek},
  title     = {A novel approach to path planning for multiple robots in bi-connected
               graphs},
  booktitle = {ICRA},
  pages     = {3613--3619},
  year      = {2009}
}

@inproceedings{boteaDiBOX2018,
    address = {Stockholm, Sweden},
    title = {Solving {Multi}-{Agent} {Path} {Finding} on {Strongly} {Biconnected} {Digraphs} ({Extended} {Abstract})},
    isbn = {978-0-9992411-2-7},
    booktitle = {Proceedings of the {International} {Joint} {Conference} on {Artificial} {Intelligence} (IJCAI)},
    author = {Botea, Adi and Bonusi, Davide and Surynek, Pavel},
    year = {2018},
    pages = {5563--5567},
}

@inproceedings{MaAIIDE17,
	author    = {Hang Ma and
               Jingxing Yang and
               Liron Cohen and
               T. K. Satish Kumar and
               Sven Koenig},
  title     = {Feasibility Study: Moving Non-Homogeneous Teams in Congested Video Game Environments},
  booktitle = {Proceedings of the {AAAI} Conference on Artificial Intelligence and Interactive Digital Entertainment (AIIDE)},
    pages = {270--272},
	year = 2017
}

@inproceedings{SilverAIIDE05,
  author    = {David Silver},
  title     = {Cooperative Pathfinding},
  booktitle = {Proceedings of the Artificial Intelligence and Interactive Digital Entertainment Conference (AIIDE)},
  pages     = {117--122},
  year      = {2005}
}

@inproceedings{WangICAPS08,
  author    = {Ko{-}Hsin Cindy Wang and
               Adi Botea},
  title     = {Fast and Memory-Efficient Multi-Agent Pathfinding},
  booktitle = {Proceedings of the International Conference on Automated Planning and Scheduling (ICAPS)},
  pages     = {380--387},
  year      = {2008}
}

@inproceedings{Li2020LifelongMP,
  author    = {Jiaoyang Li and Andrew Tinka and Scott Kiesel and Joseph W. Durham and T. K. Satish Kumar and Sven Koenig},
  title     = {Lifelong Multi-Agent Path Finding in Large-Scale Warehouses},
  booktitle = {Proceedings of the AAAI Conference on Artificial Intelligence (AAAI)},
  pages     = {11272--11281},
  year      = {2021}
}

@article{hansen2016cmaes,
  title={The {CMA} Evolution Strategy: A Tutorial},
  author={Nikolaus Hansen},
  journal={ArXiv},
  year={2016},
  volume={abs/1604.00772},
  url={https://api.semanticscholar.org/CorpusID:15038271}
}

@inproceedings{zhangLayout23,
  author    = {Yulun Zhang and Matthew C. Fontaine and Varun Bhatt and Stefanos Nikolaidis and Jiaoyang Li},
  title     = {Multi-Robot Coordination and Layout Design for Automated Warehousing},
  booktitle = {Proceedings of the International Joint Conference on Artificial Intelligence (IJCAI)},
  pages     = {5503--5511},
  year      = {2023},
}

@article{li2023study,
      title={The Study of Highway for Lifelong Multi-Agent Path Finding}, 
      journal = {ArXiv},
      author={Ming-Feng Li and Min Sun},
      volume={2304.04217},
      year={2023},
}

@inproceedings{okumura2019priority,
  title={Priority Inheritance with Backtracking for Iterative Multi-agent Path Finding},
  author={Okumura, Keisuke and Machida, Manao and D{\'e}fago, Xavier and Tamura, Yasumasa},
  booktitle={Proceedings of the International Joint Conference on Artificial Intelligence (IJCAI)},
  pages={535--542},
  year={2019},
}

@inproceedings{Jansen2008DirectionMF,
  title={Direction Maps for Cooperative Pathfinding},
  author={M. Renee Jansen and Nathan R Sturtevant},
  booktitle={Proceedings of the AAAI Conference on Artificial Intelligence and Interactive Digital Entertainment (AIIDE)},
  year={2008},
  pages={185--190},
}

@inproceedings{Cohen2015FeasibilitySU,
  title={Feasibility Study: Using Highways for Bounded-Suboptimal Multi-Agent Path Finding},
  author={Liron Cohen and Tansel Uras and Sven Koenig},
  booktitle={Proceedings of the International Symposium on Combinatorial Search (SoCS)},
  year={2015},
  url={https://api.semanticscholar.org/CorpusID:781620},
  pages={2--8}
}

@inproceedings{ChenAAAI24,
  author    = {Zhe Chen and Daniel Harabor and Jiaoyang Li and Peter Stuckey},
  title     = {Traffic Flow Optimisation for Lifelong Multi-Agent Path Finding},
  booktitle = {Proceedings of the AAAI Conference on Artificial Intelligence (AAAI)},
  pages     = {20674--20682},
  year      = {2024}
}

@phdthesis{lironPhDthesis,
  author  = "Liron Cohen",
  title   = "Efficient Bounded-Suboptimal Multi-Agent Path Finding and Motion Planning via Improvements to Focal Search",
  school  = "University of Southern California",
  year    = "2020"
}

@inproceedings{zhang2024ggo,
  author    = {Yulun Zhang and He Jiang and Varun Bhatt and Stefanos Nikolaidis and Jiaoyang Li},
  title     = {Guidance Graph Optimization for Lifelong Multi-Agent Path Finding},
  booktitle = {Proceedings of the International Joint Conference on Artificial Intelligence (IJCAI)},
  pages     = {311--320},
  year      = {2024},
  doi       = {10.24963/ijcai.2024/35}
}

@inproceedings{Jiang2024Competition,
    author    = {He Jiang and Yulun Zhang and Rishi Veerapaneni and Jiaoyang Li},
    title     = {Scaling Lifelong Multi-Agent Path Finding to More Realistic Settings: Research Challenges and Opportunities},
    booktitle = {Proceedings of the International Symposium on Combinatorial Search (SoCS)},
    pages     = {234--242},
    year      = {2024},
    doi       = {10.1609/socs.v17i1.31565}
}

@article{Jiang2026sjrl,
  author  = {He Jiang and Jingtian Yan and Yulun Zhang and Yimin Tang and Tanishq Duhan and Rishi Veerapaneni and Guillaume Sartoretti and Jiaoyang Li},
  title   = {Search-Aided Joint Agent-Environment Reinforcement Learning for Robust Lifelong Multi-Agent Path Finding with Rotations},
  journal = {arXiv},
  volume  = {abs/2608.05588},
  year    = {2026}
}

@article{Zhang2026mggo,
  author  = {Yulun Zhang and Varun Bhatt and Matthew C. Fontaine and Stefanos Nikolaidis and Jiaoyang Li},
  title   = {Optimization of Edge Directions and Weights for Mixed Guidance Graphs in Lifelong Multi-Agent Path Finding},
  journal = {arXiv},
  volume  = {abs/2602.23468},
  year    = {2026}
}

@inproceedings{ ZangAAAI25,
  author    = "Hongzhi Zang and Yulun Zhang and He Jiang and Zhe Chen and Daniel Harabor and Peter J. Stuckey and Jiaoyang Li",
  title     = "Online Guidance Graph Optimization for Lifelong Multi-Agent Path Finding",
  booktitle = "Proceedings of the AAAI Conference on Artificial Intelligence (AAAI)",
  pages     = "",
  year      = "2025",
  doi       = "",
}

@inproceedings{zhang2025tmo,
  author    = {Yulun Zhang and Alexandre O. G. Barbosa and Federico Pecora and Jiaoyang Li},
  title     = {Destination-to-Chutes Task Mapping Optimization for Multi-Robot Coordination in Robotic Sorting Systems},
  booktitle = {Proceedings of the IEEE International Symposium on Multi-Robot and Multi-Agent Systems (MRS)},
  pages     = {},
  year      = {2025},
  doi       = {10.1109/MRS66243.2025.11357255}
}

@inproceedings{YukhnevichEPIBT2025,
    title = {Enhancing {PIBT} via multi-action operations},
    author = {Yukhnevich, Egor and Andreychuk, Anton},
    year = {2026},
    booktitle = {Proceedings of the {AAAI} Conference on Artificial Intelligence (AAAI)},
}

@inproceedings{Jiang2026md-pibt,
  author  = {Zixiang Jiang and Yulun Zhang and Rishi Veerapaneni and Jiaoyang Li},
  title     = {Planning over MAPF Agent Dependencies via Multi-Dependency PIBT},
  booktitle = {Proceedings of the IEEE/RSJ International Conference on Intelligent Robots and Systems (IROS)},
  pages     = {},
  year      = {2026}
}

@inproceedings{Zhou2025lsrbp,
  title = {Loosely Synchronized Rule-Based Planning for Multi-Agent Path Finding with Asynchronous Actions},
  author = {Zhou, Shuai and Zhao, Shizhe and Ren, Zhongqiang},
  booktitle = {Proceedings of the AAAI conference on artificial intelligence},
  year = {2025},
  pages = {14763-14770},
}

@Inproceedings{Andreychuk_MAPFGPT_2025, 
title={{MAPF-GPT}: Imitation Learning for Multi-Agent Pathfinding at Scale}, 
booktitle={Proceedings of the {AAAI} Conference on Artificial Intelligence (AAAI)}, 
author={Andreychuk, Anton and Yakovlev, Konstantin and Panov, Aleksandr and Skrynnik, Alexey}, 
year={2025}, 
pages={23126-23134} }

@inproceedings{ JiangICRA25,
  author    = "He Jiang and Yutong Wang and Rishi Veerapaneni and Tanishq Harish Duhan and Guillaume Adrien Sartoretti and Jiaoyang Li",
  title     = "Deploying Ten Thousand Robots: Scalable Imitation Learning for Lifelong Multi-Agent Path Finding",
  booktitle = "Proceedings of the {IEEE} International Conference on Robotics and Automation (ICRA)",
  pages     = "1--7",
  year      = "2025",
  doi       = "",
}

@ARTICLE{guillaume2018primal,
  author={Sartoretti, Guillaume and Kerr, Justin and Shi, Yunfei and Wagner, Glenn and Kumar, T. K. Satish and Koenig, Sven and Choset, Howie},
  journal={IEEE Robotics and Automation Letters}, 
  title={PRIMAL: Pathfinding via Reinforcement and Imitation Multi-Agent Learning}, 
  year={2019},
  volume={4},
  number={3},
  pages={2378-2385},
}

@Inproceedings{Wang2023SCRIMPSC,
  title={SCRIMP: Scalable Communication for Reinforcement- and Imitation-Learning-Based Multi-Agent Pathfinding},
  author={Yutong Wang and Bairan Xiang and Shinan Huang and Guillaume Sartoretti},
  booktitle={Proceedings of {IEEE/RSJ} International Conference on Intelligent Robots and Systems (IROS)},
  year={2023},
  pages={9301-9308},
}

@inproceedings{learntofollow2024,
title={Learn to Follow: Decentralized Lifelong Multi-Agent Pathfinding via Planning and Learning},
author={Skrynnik, Alexey and Andreychuk, Anton and Nesterova, Maria and Yakovlev, Konstantin and Panov, Aleksandr},
booktitle = {AAAI},
pages={17541-17549},
year={2024},
}

@article{Novikov2025AlphaEvolveAC,
  title={AlphaEvolve: A coding agent for scientific and algorithmic discovery},
      author={Alexander Novikov and Ngân Vũ and Marvin Eisenberger and Emilien Dupont and Po-Sen Huang and Adam Zsolt Wagner and Sergey Shirobokov and Borislav Kozlovskii and Francisco J. R. Ruiz and Abbas Mehrabian and M. Pawan Kumar and Abigail See and Swarat Chaudhuri and George Holland and Alex Davies and Sebastian Nowozin and Pushmeet Kohli and Matej Balog},
  journal={ArXiv},
  year={2025},
  volume={abs/2506.13131},
}

@inproceedings{qu2026coral,
  title={CORAL: Towards Autonomous Multi-Agent Evolution for Open-Ended Discovery},
  author={Qu, Ao and Zheng, Han and Zhou, Zijian and Yan, Yihao and Tang, Yihong and Ong, Shao Yong and Hong, Fenglu and Zhou, Kaichen and Jiang, Chonghe and Kong, Minwei and Zhu, Jiacheng and Jiang, Xuan and Li, Sirui and Wu, Cathy and Low, Bryan Kian Hsiang and Zhao, Jinhua and Liang, Paul Pu},
  booktitle={Conference on Language Modeling (COLM)},
  year={2026}
}

@article{eder2026policysearchcodespace,
    title={Policy Search in Code Space for Multi-Agent Pathfinding}, 
    author={Matthias Eder and Pantelis Emmanouil and Vivek Farias and Fabian Fischer and Adam Jozefiak and Tianyi Peng and Thomas Ulz and Raphael Watschinger and Fangyu Wu and Andrew Zheng},
    year={2026},
    journal={ArXiv},
    volume={abs/2610.25946},
}

@article{Xie2026EnhancingCS,
  title={Enhancing CVRP Solver through LLM-driven Automatic Heuristic Design},
  author={Zhuo-Liang Xie and Fei Liu and Zhen-Kun Wang and Qing-Fu Zhang},
  journal={ArXiv},
  year={2026},
  volume={abs/2602.23092},
}

@article{Tang2026lateautumn,
    title={Late Autumn: LLM Agents Specialize a General Multi-Robot Planner for One Warehouse}, 
    author={Yimin Tang and Han Zhang and Shao-Hung Chan and Erdem Bıyık and Sven Koenig and Jingkai Chen},
    year={2026},
    journal={ArXiv},
    volume={abs/2611.02391},
}

@techreport{openai2026gpt6,
    author = {{OpenAI}},
    title = {{GPT-6 Astra System Card}},
    institution = {OpenAI},
    year = {2026},
    month = sep,
    url = {https://deploymentsafety.openai.com/gpt-6-astra/sec:appendix-sol-luna},
    note = {Appendix: {GPT-6 Sol, GPT-6 Luna}. \url{https://deploymentsafety.openai.com/gpt-6-astra/sec:appendix-sol-luna}}
}

@techreport{openai2026gpt61sol,
    author = {{OpenAI}},
    title = {{Addendum to GPT-6 Astra System Card: GPT-6.1 Sol}},
    institution = {OpenAI},
    year = {2026},
    month = sep,
    url = {https://deploymentsafety.openai.com/gpt-6-1-sol},
    note = {\url{https://deploymentsafety.openai.com/gpt-6-1-sol}}
}

@techreport{anthropic2026opus55,
    author = {{Anthropic}},
    title = {{Claude Opus 5.5 System Card}},
    institution = {Anthropic},
    year = {2026},
    month = sep,
    url = {https://www.anthropic.com/claude-opus-5-5-system-card},
    note = {\url{https://www.anthropic.com/claude-opus-5-5-system-card}}
}


\clearpage
\appendix
\section{Additional Experiment Setup} \label{appen:add-exp-setup}

\subsection{Example Prompt and Experiment Note}
\paragraph{Example prompt.}
We give an abridged version of the prompt for the cold-start run of Claude Opus 5.5 on \mapWarehouse{} (Section~3.2). We use the notation of Section~3 and show only the best baseline.

\begin{quote}
Write a GGO method to improve upon the mean throughput of 7.65148 achieved by CMA-ES. We run PIBT with 400 agents for 1,000 timesteps in a $33\times36$ warehouse with long straight aisles between shelves. Alternating one-way lanes combined with congestion feedback works well here.

Each call starts from the unweighted guidance graph. Implement $\boldsymbol{\omega}'=\pi(\boldsymbol{\omega},U_{E_g},\xi)$ to update move and wait costs using the previous edge weights, edge usage, and update context. Do not embed a precomputed guidance graph in the code.

Test each change with a tuning call before making a formal call. Record what you tried and how it affected throughput in the shared experiment notes, including unsuccessful changes.
\end{quote}

For this run, we provided the warehouse examples mentioned in \Cref{sec:functional-iterative-update} as comments in the initial GGO method. In an earlier warehouse run, increasing the move cost in the less frequently used direction decreased throughput. Using the geometric mean of movement edge usage in opposite directions to adjust move costs improved throughput. Increasing move costs into congested vertices yielded the largest gain. Moving each edge weight 6.25\% toward its newly computed value at each update iteration reduced oscillations.

\paragraph{Example experiment note.}
Two LLM instances modified the GGO method from formal call 11. In call 14, the first instance adjusted move costs against the preferred direction. Before adjustments using edge usage, these costs decreased from 4 to 2.5 on rows beside shelves and columns within aisles and increased from 4 to 7 on outer rows. The second instance changed the preferred directions in call 15. We paraphrase its experiment note below.

\begin{quote}
The GGO method from call 11 favored westward moves on two of the three rows in each aisle. In a tuning call, agents waited about twice as often at the western ends of the central aisles as at the eastern ends. Alternating the preferred direction of the middle row between east and west in successive aisles increased mean throughput from 8.2196 in call 11 to 8.2888 in call 15.
\end{quote}

\paragraph{Combining the two changes.}
The first instance read the same finding in the description of call 15 in CORAL. It inspected the code in the shared repository and combined the preferred directions from call 15 with the move costs from call 14. After obtaining a mean throughput of 8.3079 in a tuning call, it made formal call 16. Mean throughput increased by 0.45\% over the previous best, from 8.2888 to 8.3258 (\Cref{tab:warehouse-feedback}).

\begin{table}[!ht]
    \centering
    \small
    \begin{tabular*}{\columnwidth}{@{\extracolsep{\fill}}clr@{}}
        \toprule
        Call & Change from call 11 & Mean throughput \\
        \midrule
        11 & --- & $8.2196\pm0.0131$ \\
        14 & Adjust move costs & $8.2647\pm0.0122$ \\
        15 & Alternate directions & $8.2888\pm0.0128$ \\
        16 & Combine both changes & $8.3258\pm0.0155$ \\
        \bottomrule
    \end{tabular*}
    \caption{Selected formal calls on \mapWarehouse{}. We report mean throughput $\pm$ one standard error over the 50 LMAPF simulations of the last guidance graph in each call.}
    \label{tab:warehouse-feedback}
\end{table}

\subsection{Computational Limits}
We limit PIBT to 1\,s per timestep. The evaluator imposes no memory limit per LMAPF simulation. CORAL restarts an LLM instance after 1,200\,s without output unless it is waiting for an evaluation.

We allow 20\,s per application of $\pi$ during discovery and 1,200\,s during transfer to larger warehouses. In the run above, we allow 420\,s per tuning or formal call, including the evaluation of the starting guidance graph and all $K$ update iterations.

\end{document}